\documentclass[11pt,a4paper]{article}
\usepackage[margin=28mm,top=26mm,bottom=26mm]{geometry}
\usepackage[T1]{fontenc}
\usepackage{mathpazo,microtype,amsmath,amssymb,amsthm,mathtools}
\usepackage{enumitem,xcolor,needspace,tikz}
\definecolor{blueblack}{HTML}{14465E}
\definecolor{ink}{HTML}{15334A}
\definecolor{sea}{HTML}{006D69}
\definecolor{rust}{HTML}{99401E}
\usepackage[colorlinks,allcolors=blueblack,pdfauthor={Peter Bro Miltersen},
pdftitle={A deterministic algorithm for finding set maxima using O(n log log n) comparisons}]{hyperref}
\newcommand{\ceil}[1]{\left\lceil #1 \right\rceil}
\newcommand{\floor}[1]{\left\lfloor #1 \right\rfloor}
\newcommand{\doi}[1]{\href{https://doi.org/#1}{doi:\nolinkurl{#1}}}
\newcommand{\LeftSide}{\mathsf{L}}
\newcommand{\RightSide}{\mathsf{R}}
\newcommand{\subhead}[1]{\par\medskip\noindent\textbf{#1}\enspace}
\newcommand{\algo}[1]{\textsc{#1}}
\newtheorem{theorem}{Theorem}
\newtheorem{lemma}[theorem]{Lemma}
\setlist{itemsep=2pt,topsep=5pt,leftmargin=*}

\title{\vspace{-2.1em}\LARGE\bfseries A deterministic algorithm for finding\\[2pt]
set maxima using \(\boldsymbol{O(n\log\log n)}\) comparisons}
\author{Peter Bro Miltersen}
\date{\today\vspace{-1.3em}}
\begin{document}
\maketitle

\begin{abstract}
We present a deterministic algorithm that, for any family of \(n\)
nonempty subsets of \(n\) keys, finds a maximum of each subset
using \(O(n\log\log n)\) comparisons in~the~worst~case.
\end{abstract}

\section{Introduction}

The \emph{set maxima problem} first appeared in the paper of Graham, Yao and
Yao~\cite[Sect.~7]{GYY}, who asked for minima of sets of distinct keys.
Reversing the order exchanges minima and maxima.
In our formulation we are given \(n\) labelled keys with unknown real
values and a family \(S_1,\ldots,S_m\) of nonempty subsets of the keys. For
each \(S_i\) we must name a member of maximum value. The sets are known in
advance and may overlap arbitrarily. We use the classical comparison model
known from the study of sorting algorithms. The only way to learn about the
real values is to ask whether the value of one key is at most that of
another. We may compare any two keys. All other computation is free.

For \(m=n\), sorting the keys solves the problem using \(O(n\log n)\)
comparisons. Goddard, Kenyon, King and Schulman~\cite[Theorem~3.3]{GKKS}
gave a randomized algorithm using \(O(n)\) comparisons in expectation,
but we are not aware of any previous deterministic algorithm beating the
sorting bound. The present contribution is such an algorithm.

\begin{theorem}\label{thm:sets}
For every family of at most \(n\) nonempty subsets of \(n\) keys, a
deterministic algorithm finds a maximum of each set using \(O(n\log\log n)\)
comparisons in the worst case.
\end{theorem}

For arbitrary \(m\), the algorithm uses \(O((n+m)\log\log(n+4))\)
comparisons. Thus the bound of Theorem~\ref{thm:sets} holds whenever
\(m=O(n)\).

We have proved Theorem~\ref{thm:sets} and its extension to arbitrary \(m\)
in Lean~4. The ancillary files contain the Lean sources and a guide to the
proofs.

\subsection{Consequences of Theorem~\ref{thm:sets}}\label{sec:consequences}

\subhead{Verifying proposed maxima.}
For \emph{any} number of sets on \(n\) keys we can verify a proposed
list of maxima using \(O(n\log\log n)\) comparisons. For the family of
all pairs, finding the maxima requires \(\Omega(n\log n)\) comparisons,
since for distinct values the answers determine the sorted order.

We first check without comparisons that each proposed maximum belongs
to its set. For each key \(x\) proposed at least once, we form the union
of the sets for which it is proposed. All proposals for \(x\) are
correct if and only if \(x\) is a maximum of this union. We find a
maximum of each of the at most \(n\) unions by Theorem~\ref{thm:sets}
and compare it with the corresponding \(x\).

\subhead{Verifying a partial order.}
Kenyon-Mathieu and King~\cite{KMK} studied partial order verification.
In the version we consider, each vertex of a directed graph carries a
key, and different keys may have equal values. We want to know whether
the value at \(u\) is at most that at \(v\)
for every edge \(u\to v\). This is the preceding problem for pairs,
with \(v\) the proposed maximum of \(\{u,v\}\). At each vertex with
in-neighbors we compare its value with the largest of theirs. This is
the reduction given by Goddard et al.~\cite[Sect.~1]{GKKS}, who
attribute the problem to Yao. It also works for strict inequalities.

\subhead{The \(t\) largest keys of each set.}
In the \(t\)-maxima problem of Goddard et al.~\cite[Sect.~3]{GKKS},
we want the \(t\) largest keys of each set in nonincreasing order of value, or all
its keys if it has fewer than \(t\). For at most \(n\) sets on \(n\)
keys we apply Theorem~\ref{thm:sets} to the nonempty sets in each of
\(t\) rounds. After each round we remove from each nonempty set just the
key reported for that set. For fixed \(t\) this takes \(O(n\log\log n)\)
comparisons.

\subhead{Verifying a minimum-weight basis.}
Suppose we are given a basis \(B\) of a known matroid on \(n\) elements
with unknown weights. For each \(e\notin B\), the elements we can
remove from \(B\) in exchange for \(e\) form the set
\[
             S_e=\{b\in B:(B\setminus\{b\})\cup\{e\}
                           \text{ is a basis}\}.
\]
This is the fundamental circuit of \(e\) with respect to \(B\), with
\(e\) removed. Liberatore~\cite[Sect.~3.2]{Lib} studied the problem of
finding the maxima of these sets for simple binary matroids.

For any matroid, \(B\) has minimum weight if and only if no such
exchange decreases its weight. Indeed, if no exchange improves \(B\),
then each \(e\notin B\) is spanned by the elements of \(S_e\), all of
weight at most that of \(e\). Hence for every weight threshold the
elements of \(B\) at or below the threshold span all elements at or
below it. No basis can have more elements at or below any threshold.

To test optimality we apply Theorem~\ref{thm:sets} to find a heaviest
element of each nonempty \(S_e\) and compare its weight with that of
\(e\). For each \(b\in B\) the set of possible replacements is
\(\{e\notin B:b\in S_e\}\). A second application with the order
reversed gives a lightest replacement whenever one exists. In all
we use \(O(n\log\log n)\) comparisons.

\subsection{Outline of the algorithm}

The keys are ordered by increasing value, with ties broken by
label.\footnote{If the label of \(x\) is smaller than that of \(y\), then
\(x\) precedes \(y\) in the refined order exactly when the value of \(x\) is
at most that of \(y\).} The \emph{winner} of a set is its greatest key in
this order. Suppose we divide the keys at the median, putting the smallest
\(\ceil{n/2}\) keys on the left and the others on the right. We can tell
which side contains the winner of each set without knowing the order within
either side. If a set has a key on the right, its winner is on the right.
Otherwise its winner is on the left.

In this outline we assume \(m\le n\), as in Theorem~\ref{thm:sets}. We use a
bipartite graph with the \(n\) keys in the lower layer and \(m\) set
vertices in the upper layer, for a total of at most \(2n\) vertices. We join
each set vertex to the keys in its set. Once we have divided the keys, we
can put each set vertex on the side containing its winner without further
comparisons. We call the resulting partition of the vertices a \emph{cut}.
Each set retains its winner, so we can delete the edges between the two
sides and recurse on the two induced graphs.

\Needspace{5\baselineskip}
Before each cut we set aside all connected components of the current graph
with at most \(\ceil{\log n}+1\) vertices. This leaves few components at
each level, a fact we will use to count the possible sequences of cuts. We
solve each component we set aside by sorting its keys. These sorts together
cost \(O(n\log\log n)\) comparisons, since the components are disjoint. A
subproblem with a single key needs no comparisons. The key wins every set in
the subproblem.

Computing each median from scratch gives a bound of \(O(n\log n)\)
comparisons. To improve it, we count the possible \emph{traces}, where a
trace records all the median cuts. Whenever a cut separates the endpoints of
an edge, the key is on the left and the set vertex on the right. Indeed, if
the key were on the right, the adjacent set vertex would be there too. In
Section~\ref{sec:sets} we use this fact to choose a spanning forest for each
trace. The restriction of this forest to each component encountered in the
recursion is connected, and we can specify the forest in \(O(n)\) bits.

For each forest edge we record the level of the recursion at which its
endpoints separate, if ever. There are \(O(\log n)\) levels, so this takes
\(O(\log\log n)\) bits per edge. At a cut we now know which forest edges
have their endpoints on opposite sides.

In each remaining component, one bit gives the side of one vertex and hence
determines the sides of all its vertices. At each level the remaining
components are disjoint and each has more than \(\log n\) vertices. We
therefore need \(O(n/\log n)\) such bits per level and \(O(n)\) in all. The
entire trace can be recovered from \(O(n\log\log n)\) bits. We use this
encoding only to bound the number of traces. The algorithm must find the
actual trace without being given its encoding.

Given \(W\) possible traces, how many comparisons do we need to identify the
actual trace? In Section~\ref{sec:median} we show that \(O(n\log\log n+\log
W)\) suffice. We choose overlapping intervals of recursion levels. Along
each path we build a separate collection of sorted lists for each interval
we reach. To find the median we can use the lists for all intervals
containing the current level. Each list remains sorted on either side of the
cut, so we can reuse it.

A trace determines the relative order of any two keys separated by one of
its cuts. We use this information to build the lists. Each possible trace
starts with weight one. To insert a key we use the current weights to choose
a list and a slot in it, then test whether the key belongs there. We make
the choice so that if the test fails we can eliminate traces carrying a
constant fraction of the total weight.

Since \(\log W=O(n\log\log n)\), the total cost is \(O(n\log\log n)\)
comparisons.
Between comparisons the algorithm may enumerate all orders of the keys.
Its running time can therefore be much larger than the number of comparisons.

\subsection{Earlier questions and comparison bounds}

Goddard et al.~\cite[Sect.~4, question~1]{GKKS} asked what bounds on the
number of comparisons a deterministic algorithm could achieve for set
maxima. Brodal and Skyum~\cite[p.~2]{BS} asked whether there are families of
\(n\) sets on \(n\) keys for which finding a maximum of each set requires
\(\Omega(n\log n)\) comparisons. Desper~\cite[Sect.~7, p.~37]{Desper} asked
explicitly whether, for \(m=n\), a deterministic algorithm can solve the
problem using \(o(n\log n)\) comparisons. Theorem~\ref{thm:sets} answers the question of
Brodal and Skyum in the negative and that of Desper in the affirmative.

Pettie~\cite[p.~379]{Pettie} lists several elementary bounds on the number
of comparisons used by deterministic algorithms for the general problem. In
particular, scanning the sets one by one takes \(O(n)\) comparisons if the
sum of their sizes is \(O(n)\). For \(m\le n\), Theorem~\ref{thm:sets}
also applies when this sum is \(\Theta(n^2)\).

\subsection{Organization of the paper}

In Section~\ref{sec:sets} we specify which median cuts the algorithm needs
and bound the number of possible traces. We deduce Theorem~\ref{thm:sets}
using Lemma~\ref{lem:median}, which bounds the number of comparisons needed
to identify the actual trace. In Section~\ref{sec:median} we prove
Lemma~\ref{lem:median} by showing how to build and reuse sorted lists to
find the successive cuts. In Section~\ref{sec:discussion} we compare our
techniques with earlier ones and explain why our analysis falls short of
a linear bound for \(n\) sets on \(n\) keys.

\section{Finding set maxima by recursive median cuts}\label{sec:sets}

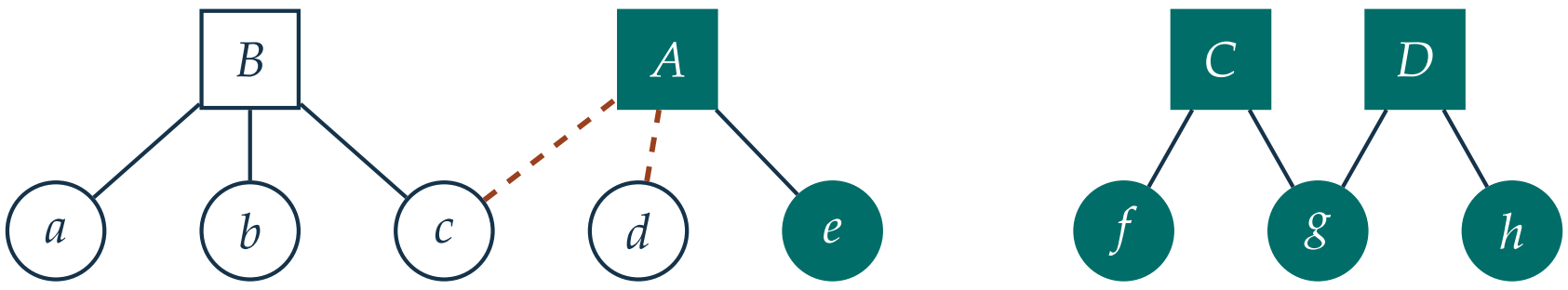
\begin{figure}[ht]
\centering
\begin{tikzpicture}[x=1.38cm,y=1cm,
  vertex/.style={draw=ink,thick,minimum size=6.9mm,inner sep=0pt,font=\small},
  leftpart/.style={vertex,fill=white,text=ink},
  rightpart/.style={vertex,fill=sea,draw=sea,text=white},
  member/.style={line width=.8pt,draw=ink},
  cut/.style={line width=1.1pt,dashed,draw=rust}]
\foreach \x/\k in {0/a,1/b,2/c,3/d}
  \node[leftpart,circle] (\k) at (\x,0) {\(\k\)};
\foreach \x/\k in {4/e,5.5/f,6.5/g,7.5/h}
  \node[rightpart,circle] (\k) at (\x,0) {\(\k\)};
\node[leftpart] (B) at (1,1.22) {\(B\)};
\foreach \x/\k in {3.15/A,6/C,7/D}
  \node[rightpart] (\k) at (\x,1.22) {\(\k\)};
\foreach \k in {a,b,c} \draw[member] (\k)--(B);
\foreach \k in {c,d} \draw[cut] (\k)--(A);
\draw[member] (e)--(A);
\draw[member] (f)--(C)--(g)--(D)--(h);
\end{tikzpicture}
\caption{A cut with eight keys in increasing order from \(a\) to \(h\).
Unfilled vertices go to the left and filled vertices to the right. Before
the cut both components have more than \(t=4\) vertices. Since \(e\)
belongs to \(A\), the vertex for \(A\) goes to the right and loses the
dashed edges to \(c\) and \(d\). The component containing \(C\) and \(D\)
goes intact to the right.}\label{fig:sets}
\end{figure}

We represent the family \(S_1,\ldots,S_m\) by its bipartite incidence graph
\(\mathcal{G}\). As in Figure~\ref{fig:sets}, the \(n\) keys form the lower
layer and the \(m\) set vertices \(v_1,\ldots,v_m\) form the upper layer. We
use a distinct vertex for each index, even if some of the sets coincide. The
neighbors of \(v_i\) in \(\mathcal{G}\) are precisely the keys in \(S_i\).

\Needspace{8\baselineskip}
We may assume \(n\ge1\), since otherwise the family is empty. All logarithms
are to base two. In the recursion tree, the \emph{height} of a call bounds
the number of cuts on any path from that call to a leaf. Each child has
height one less than its parent. We write \(H\) for the initial height of
the recursion and \(t\) for the size threshold for setting components aside.
We will use \(O((n+m)h)\) comparisons, where
\[
  H=\ceil{\log n},\qquad h=\ceil{\log(H+2)},\qquad t=H+1 .
\]
Since \(h=O(\log\log(n+4))\), this gives the bound stated after Theorem~\ref{thm:sets}.

The procedure \algo{Divide} below specifies which cuts to make. We will
explain later how to find them with few comparisons. The arguments of
\algo{Divide} are an induced subgraph \(G\) of \(\mathcal{G}\) and a height
\(j\). The initial call is \mbox{\algo{Divide}\((\mathcal{G},H)\)}. In each
call \mbox{\algo{Divide}\((G,j)\)}, the neighbors of each set vertex \(v_i\)
in \(G\) are the remaining candidates for the winner of \(S_i\).

To \emph{retire} a component is to save it for later and remove it from the
current call. We denote the left and right sides of a cut by \(\LeftSide\)
and \(\RightSide\), respectively, and write \(G[\LeftSide]\) and
\(G[\RightSide]\) for the graphs they induce.

\begin{center}
\begin{minipage}{.96\linewidth}
\hrule\medskip
\noindent\textbf{Divide}\((G,j)\)\hfill
\textit{\(G\) has at most \(2^j\) keys}\\[3pt]
\begin{tabular}{@{}r@{\quad}p{.91\linewidth}@{}}
1 & If \(j=0\), save \(G\) and return.\\
2 & Retire each component with at most \(t\) vertices. If no vertices remain, return.\\
3 & Let \(M\) be the number of remaining keys. Put the smallest
    \(\ceil{M/2}\) keys in \(\LeftSide\) and the other keys in \(\RightSide\).\\
4 & Put each set vertex in \(\RightSide\) if it has a neighbor in \(\RightSide\),
    and in \(\LeftSide\) otherwise.\\
5 & Call \algo{Divide}\((G[\LeftSide],j-1)\) and then
    \algo{Divide}\((G[\RightSide],j-1)\).
\end{tabular}
\par\medskip\hrule
\end{minipage}
\end{center}

In step~3 we take the median of the keys in all remaining components
together. In particular a whole component may go to one side, as in
Figure~\ref{fig:sets}. Each set vertex stays on the same side as its winner
and thus retains a neighbor. Since each child receives at most half the keys
rounded up, a call of height \(j\) has at most \(2^j\) keys. At height zero
the sole key of any nonempty call wins every set in that call.

After learning the cuts, we sort the keys of each retired component in
increasing order of value, breaking ties by label. For each set vertex in
the component we report its last neighbor in that order. Each key occurs in
at most one group we sort, and each group contains at most \(t\) keys. These
sorts take \(O(n\log(t+1))=O(nh)\) additional comparisons.

Computing each median from scratch would give an \(O(n\log n)\) bound on the
total number of comparisons. We therefore use \algo{Divide} only to specify
which cuts we want. To save comparisons we look for its entire \emph{trace},
the tree of calls together with the cuts made in step~3.

By simulating \algo{Divide} on every possible order of the keys we can
enumerate all possible traces without comparing any key values. We then
use comparisons to determine which of these traces corresponds to the
actual order of the keys.

\Needspace{5\baselineskip}
We learn the cuts in the order prescribed by \algo{Divide}, since the
earlier cuts determine which keys reach each later call. In choosing
comparisons, however, we can look ahead. Suppose that in one possible
trace a later cut puts \(x\) in \(\LeftSide\) and \(y\) in \(\RightSide\). If a
comparison tells us that \(y\) precedes \(x\), we can rule out that
trace even before we know the first cut.

\subsection{The cost of learning a trace}

How many comparisons suffice to identify the actual trace of
\algo{Divide} among \(W\) possible traces? We give a bound for a more
general class of recursive procedures, which we call \emph{plans}. Each
plan specifies when to stop and which keys to discard before each median
cut.

For \(r\ge1\) keys we put \(H=\ceil{\log r}\) and \(h=\ceil{\log(H+2)}\).
In \algo{Divide}, \(r=n\), so \(H\) and \(h\) have the same values as
before.

A plan starts with all \(r\) keys at height \(H\). A call at height \(j>0\)
may stop, or it may discard some keys and split the remaining \(M\) keys,
putting the smallest \(\ceil{M/2}\) on the left and the rest on the right.
It then makes one call per side at height \(j-1\), starting with the left
side. At height zero it stops. In \algo{Divide}, the discarded keys are
those in the retired components, and a call at positive height stops if no
vertices remain. Decisions about discarding keys and stopping can depend
only on the cuts already made and on data known before the first comparison,
such as the family of sets in \algo{Divide}. In particular the second call
may depend on the entire record of the first. A \emph{trace} is the
resulting tree of calls with stops marked. At each cut we record the set of
remaining keys and the subset sent to the left. No internal order on either
side is recorded.

\begin{lemma}\label{lem:median}
If a plan on \(r\) keys has at most \(W\) possible traces, there is a
deterministic algorithm that learns the trace for the actual order of the
keys using \(O(rh+\log W)\) comparisons in the worst case.
\end{lemma}

We prove Lemma~\ref{lem:median} in Section~\ref{sec:median}. The lemma
applies to \algo{Divide}. The graph and the preceding cuts determine which
components retire. Once we know the current cut of the keys, step~4
determines the side of each remaining set vertex.

\subsection{Encoding the cuts of a graph}\label{sec:forest}

To bound the number \(W\) of traces of \algo{Divide}, we encode each trace
in \(O((n+m)h)\) bits. For each trace we will choose a spanning forest that
we can specify by giving only the degree of each vertex in the forest.

We give the argument for graphs with oriented edges. In \(\mathcal{G}\) the
vertex types already determine the orientation, from keys to set vertices.
By step~4, if a key is on the right, so is every set vertex adjacent to it.
Thus every edge crossing a cut points from left to right.

A \emph{record} specifies the side of every remaining vertex at each cut.
Each execution of \algo{Divide} gives such a record. Restricting its cuts to
the keys recovers the trace, so it suffices to count records.

We define records recursively.
The initial call is on the whole graph at height \(H\). In a call of
height \(j>0\), exactly the components of size at most \(H+1\) retire.
We take components in the underlying undirected graph.

The record is empty at height zero or if no vertices remain. Otherwise it
consists of a cut of the remaining vertices into a left side and a right
side, together with a record at height \(j-1\) for each of the two induced
subgraphs. The following lemma applies to a broader class of cuts than the
median cuts of \algo{Divide}. We allow any cut in which every crossing edge
points from left to right. Either side may be empty.

\begin{lemma}\label{lem:forest}
For every orientation of a graph on \(N\) vertices and every integer
\(H\ge0\), there are at most \(2^{5N}(H+1)^N\) records of initial
height \(H\).
\end{lemma}

\begin{proof}
Fix the oriented graph and \(H\). A cut that is made in a call of height \(j\)
has \emph{level} \(H-j+1\), so the levels run from \(1\) at the root to \(H\).
An edge is \emph{separated} at level \(i\) if a cut at that level puts its
endpoints on opposite sides. Until an edge is separated, its endpoints lie in
the same component of the current graph, so they enter the same calls and can
only retire together. Thus each edge is separated at one level or never.

\subhead{What a good forest would give us.}
Consider a record, and suppose we have a spanning forest \(F\) of the graph,
with one tree per component, such that
\begin{center}
\emph{for every component \(K\) of the graph entering any call,
\(F\) restricted to \(K\) is connected.}
\end{center}
Then the record is determined by \(F\), a mark on each edge of \(F\) giving
the level at which it is separated or saying that it never is, and one bit per
surviving component at each cut, giving the side of its first vertex in a
fixed order of the vertices. Indeed, suppose we know the graph entering a
call. The size rule tells us which components retire. In a surviving component
\(K\), the edges of \(F\) whose endpoints lie on opposite sides are exactly
those marked with the current level. Since these and the other edges of \(F\)
inside \(K\) connect all of \(K\), the side of one vertex determines the sides
of all. Hence we know the cut and the graphs entering both child calls, and
the claim follows by induction from the root.

The marks and side bits are few enough for the bound we want. But \(F\) may
depend on the record, and naming an arbitrary spanning forest can take on the
order of \(N\log N\) bits. We need a forest that is both connected inside
every component and cheap to name.

\subhead{Finding the forest by minimizing weight.}
Edges inside a component \(K\) entering a call have not yet been separated,
while edges leaving \(K\) have been. If edges separated later weigh less, a
minimum-weight spanning forest should therefore connect \(K\) internally
before using any edge that leaves it. We obtain such weights as differences
of vertex values, a choice that will also make the forest cheap to name. For
each vertex \(v\) let
\[
       z_v=\sum_{i=1}^{H} \epsilon_i(v)4^{-i},
\]
where \(\epsilon_i(v)=1\) if \(v\) goes to the right at level \(i\), and
\(\epsilon_i(v)=0\) if it goes to the left or has already retired. We can
write \(z_v\) in base~\(4\) as \(0.\epsilon_1(v)\cdots\epsilon_H(v)\), with
one digit for each level. The digits for levels after \(v\) retires are all
zero. We give each edge \(u\to v\) the weight \(z_v-z_u\).

If the edge is never separated, \(u\) and \(v\) have the same digits and the
weight is zero. If it is separated at level \(i\), the digits agree before
level \(i\). At level \(i\) the edge points from left to right, so this digit
contributes \(+4^{-i}\). The later digits contribute at most
\(\sum_{k>i}4^{-k}=\tfrac13 4^{-i}\) in absolute value, whatever happens to
\(u\) and \(v\) after they part. Hence
\[
        \tfrac23\,4^{-i}\ \le\ z_v-z_u\ \le\ \tfrac43\,4^{-i}.
\]
The upper bound for level \(i+1\) is \(\tfrac13 4^{-i}\), which is below the
lower bound for level \(i\). Thus an edge separated later, or never, weighs
strictly less than one separated earlier.

Let \(F\) be any spanning forest of minimum total weight, and suppose its
restriction to some component \(K\) entering a call is not connected. Since
\(K\) is connected, it has an edge \(e\) joining two components of this
restriction. The path in \(F\) between the endpoints of \(e\) cannot stay
inside \(K\), so it contains an edge \(f\) with exactly one endpoint in \(K\).
The edge \(f\) was separated before this call, since otherwise both its
endpoints would lie in \(K\). The edge \(e\) was not, so it weighs less than
\(f\). Replacing \(f\) by \(e\) gives a spanning forest of smaller weight, a
contradiction. Every minimum-weight spanning forest therefore has the
required property.

\subhead{Naming the forest by its degrees.}
The weights depend on the record, which we do not know when decoding. But
because they are differences, the total weight of a spanning forest \(F'\)
can be summed vertex by vertex:
\[
   \sum_{(u\to v)\in F'}(z_v-z_u)
   =\sum_v \bigl(\deg^-_{F'}(v)-\deg^+_{F'}(v)\bigr)z_v .
\]
Two spanning forests with the same in-degrees and out-degrees thus have equal
weight, \emph{whatever the record}. We fix an order of all spanning forests,
independent of the record, and let \(F\) be the first one of minimum weight.
No earlier forest has the same in-degrees and out-degrees as \(F\), since it
would also have minimum weight. Hence \(F\) is simply the first forest in the
fixed order with its degrees, and the two degree lists determine it without
reference to the cuts.

\subhead{Counting.}
The in-degrees of \(F\) sum to its number of edges, which is at most \(N\),
and so do its out-degrees. Writing each list in unary, with one separator
after each of the \(N\) entries, takes at most \(2N\) bits. With padding, the
two lists take exactly \(4N\) bits. Given \(F\), there are at most
\((H+1)^N\) ways to mark its edges in a fixed order.

We list the side bits call by call, each call before its children and the left
child before the right, with the components in each call ordered by their first
vertices. In the induction above, the components are known before their bits
are needed, so each bit can be matched to its component. The surviving
components at any one level are disjoint and have at least \(H+2\) vertices
each, so there are at most \(N/(H+2)\) of them. Over all \(H\) levels this
gives at most \(HN/(H+2)\le N\) side bits, which we pad to exactly \(N\).

Every record is therefore determined by \(5N\) bits and one of at most
\((H+1)^N\) markings, so there are at most \(2^{5N}(H+1)^N\) records.
\end{proof}

\begin{proof}[Proof of Theorem~\ref{thm:sets}]
The record of an execution of \algo{Divide} determines its trace on the
keys. Lemma~\ref{lem:forest} with \(N=n+m\) therefore gives \(\log
W=O((n+m)h)\), since \(\log(H+1)\le h\) and \(h\ge1\). By
Lemma~\ref{lem:median} we can learn the trace using \(O((n+m)h)\) comparisons.
Sorting the keys in the retired components costs \(O(nh)\) further
comparisons. For \(m\le n\) this gives the stated bound.
\end{proof}

\Needspace{9\baselineskip}
\section{Learning the median cuts}\label{sec:median}

We now prove Lemma~\ref{lem:median}. Given a plan on \(r\) keys with at
most \(W\) possible traces, we want to learn the actual trace using
\(O(rh+\log W)\) comparisons in the worst case. Here \(H=\ceil{\log r}\)
and \(h=\ceil{\log(H+2)}\). If \(H=0\) there is no cut to learn, so we
assume \(H\ge1\).

Finding each median from scratch costs \(O(r)\) comparisons per height, or
\(O(rH)\) in all. How can we use the bound on the number of traces? If the
order were one of \(W\) given permutations, we could sort the keys using at
most \(\log W+2r\) comparisons by a theorem of Fredman~\cite{Fredman}. But
many orders can give the same trace. A plan that splits \(2s\) keys at
their median and stops on both sides leaves \((s!)^2\) orders for each
trace. Either relative order of two keys in the same half is possible.

\subhead{What one trace tells us.}
Consider a call at height \(j\). Suppose we know the trace. How much does
it tell us about the order of the keys that reach a given height \(t<j\)?
Each descendant call at height \(t\) receives at most \(2^t\) keys. If two
keys enter different calls at that height, the trace tells us which is
smaller, since it went left at the cut that separated them. We can
therefore distribute the keys reaching height \(t\) over \(2^t\) lists,
putting at most one key from each call on any list. The trace alone tells
us how to sort every list.

If \(t\) is well below \(j\), the number of lists is small compared with
the bound \(2^j\) on the number of keys in the current call. In
Section~\ref{sec:select} we will show how to find the median cut with few
comparisons given a small number of sorted lists. A list remains sorted
when we restrict it to one side of a cut, so we can reuse it. Along each
path we will choose overlapping intervals of heights and build a separate
collection of lists for each interval.

We do not know the actual trace, but we can let the possible traces vote on
where to insert each key. A \emph{slot} in a list is a position for
inserting a new key. A list of \(k\) keys has \(k+1\) slots, one at the
beginning and one immediately after each key. A key belongs in a slot if
inserting it there keeps the list sorted. We will choose a slot so that
either the key belongs there or we can eliminate traces carrying a constant
fraction of the total weight. A trace makes no prediction of this kind for a
key that fails to reach height \(t\). If such traces carry enough weight, we
defer the key. If we are building lists for more than one height, we can try
again for a shorter interval, looking less far ahead.

We first show how to find a cut from sorted lists, then how to build the
lists by voting, and then when to build them. Finally we add up the costs.

\subsection{Taking a cut from sorted lists}\label{sec:select}

Consider a cut at height \(j\) with \(M\le2^j\) remaining keys. Suppose
that all but \(u\) of these keys are arranged in \(g\) disjoint sorted
lists, where
\[
                         g\le 2^{j-2h}.
\]
We call the \(u\) keys on no list \emph{loose}. We claim that for any
integer \(0\le q\le M\) we can find the set \(D\) of the \(q\) smallest
keys using \(O(2^{j-h}+u)\) comparisons. For the median cut we take
\(q=\ceil{M/2}\). By \emph{linear selection} we mean the deterministic
algorithm of Blum et al.~\cite{BFPRT}, which finds the smallest keys of a
set, in any prescribed number, using a linear number of comparisons.

We put \(s=2^h\) and sample every \(s\)-th member of each list, starting
with the \(s\)-th. A prefix of a list consists of one block of \(s\) keys
per sample in it, followed by fewer than \(s\) further keys. Thus if we
take one prefix, possibly empty, from each list and these contain \(w\)
samples in all, their union has between \(sw\) and \(sw+sg\) keys.

The listed keys in \(D\) form such a union of prefixes. There are at least
\(q-u\) and at most \(q\) of them, so the number \(w\) of samples in \(D\)
satisfies
\[
      \ceil{(q-u)/s}-g\ \le\ w\ \le\ \floor{q/s}.
\]
The samples in \(D\) are the \(w\) smallest samples. We use linear
selection to find two sets of samples. The set \(T_1\) consists of the
\(\max(0,\ceil{(q-u)/s}-g)\) smallest samples. The set \(T_2\) consists of
the \(\floor{q/s}\) smallest samples, or all samples if there are fewer.
Then \(D\) contains every sample in \(T_1\) and no sample outside \(T_2\).

In each list the prefix belonging to \(D\) lies between two known prefixes.
The \emph{lower prefix} of a list ends at its last sample in \(T_1\), and
is empty if there is none. The \emph{upper prefix} ends just before its
first sample outside \(T_2\), and is the whole list if there is none. All
keys in lower prefixes belong to \(D\), and all listed keys in \(D\) belong
to upper prefixes. The lower prefixes contain at least \(s|T_1|\) keys and
the upper prefixes at most \(s|T_2|+sg\). Since \(|T_2|-|T_1|\le g+u/s\),
at most \(2sg+u\) listed keys lie in an upper prefix but not in the lower
prefix of the same list. Together with the \(u\) loose keys, these give at
most \(2sg+2u\) candidates for the remaining places in \(D\). We fill those
places by linear selection among the candidates. In particular, if \(g=0\),
all \(M\) keys are loose and we simply use linear selection on them.

There are at most \(2^j/s\) samples, so the number of comparisons is
\[
              O(2^j/s+sg+u)=O(2^{j-h}+u).
\]

There are at most \(2^{H-j}\) calls at height \(j\). Thus the first term
contributes a total of
\[
   O\left(\sum_{j=1}^{H}2^{H-j}\,2^{j-h}\right)=O(H2^{H-h})=O(r),
                                                              \tag{1}
\]
since \(2^H<2r\) and \(2^h\ge H+2\). It remains to build the lists with few
comparisons and to bound the sum of the numbers of loose keys over all
cuts.

\subsection{Building lists by weighted voting}\label{sec:insert}

We now show how to use the possible traces to choose a list and a slot for
a key. The traces may disagree about where the key belongs, and a single
trace may allow several slots. We will choose a slot so that each way of
missing it rules out traces carrying a constant fraction of the total
weight.

At the start of the algorithm we enumerate the orders of the \(r\) keys,
group them by their traces and give each trace weight one. We remove an
order as soon as it disagrees with a comparison made in building the lists
or with a median cut we have found. For a median cut we need only record
which keys go left. We call the orders we have not removed the
\emph{remaining orders}. The weight of a trace becomes zero when its last
order is removed. Apart from this, weights change only when we defer a key,
as specified below. The \emph{mass} of a collection of traces is the
fraction of the current total weight that it carries. The trace of the
actual order always has positive weight, so the total is never zero.

We are given a batch of keys and \(g\ge1\) empty lists. Each key of the
batch will end up on one of the lists, in sorted order, or be
\emph{deferred}. The predictions of the traces are expressed by labels.
These are distinct from the fixed key labels used to break ties. Each trace
of positive weight assigns labels from a totally ordered set to some of the
keys in the batch, possibly none. We require two properties.
\begin{enumerate}
\item In every remaining order for the trace, the labels of the labelled keys
form a nondecreasing sequence.
\item Each label occurs on at most \(g/8\) keys of the batch.
\end{enumerate}
By the first property, a trace predicts the order of any two keys to which
it gives distinct labels. In the example at the beginning of this section,
the label of a key is the position, from left to right, of the call it
enters at height \(t\). Keys that do not reach that height have no label.
At most \(2^t\) keys receive any one label. To satisfy the second property
we allow \(8\cdot 2^t\) lists, eight times as many as we needed for a
single trace.

As long as some key of the batch is neither on a list nor deferred, we
either defer a key or attempt an insertion. We break ties in all choices by
fixed rules.

\subhead{Deferring a key.}
Suppose that for some key of the batch not yet deferred, the traces leaving
it unlabelled have mass at least \(1/8\). We then defer one such key,
removing it from its list if it is on one, and halve the weight of every
trace that leaves it unlabelled. We eliminate no orders. Since the traces
whose weights we halve have mass at least \(1/8\), the total weight falls
by at least a sixteenth.

\subhead{Choosing a list.}
Suppose instead that there is no such key. We pick any key \(x\) that is
neither on a list nor deferred. For each list and each trace we count the
members of the list with the same label as \(x\), taking the count to be
zero if \(x\) is unlabelled. For each trace these counts sum to at most
\(g/8\) by the second property of the labels. We average each list's count
over the traces using their current weights. The \(g\) averages sum to at
most \(g/8\), so we can choose a list whose average is at most \(1/8\).

How much do the traces tell us about the position of \(x\) in this list? A
trace \emph{allows} an outcome of a comparison if at least one of its
remaining orders gives that outcome. For any member \(y\) of the chosen
list, a trace that allows both outcomes of comparing \(x\) with \(y\) must
leave \(x\) unlabelled, leave \(y\) unlabelled, or give both the same
label. We chose \(x\) among the undeferred keys, and a deferral of \(y\)
would have removed it from the list. As no key now qualifies for deferral,
the traces leaving \(x\) unlabelled have mass less than \(1/8\), and the
same holds for \(y\). In the third case the list contains at least one key
with the same label as \(x\). The mass of such traces is therefore at most
the average count, which is at most \(1/8\).

Thus for each \(y\) the traces allowing both outcomes have mass less than
\(3/8\). We write \(x\prec y\) if \(x\) precedes \(y\), and \(\mu(x\prec
y)\) for the mass of the traces allowing this outcome. Only the traces
allowing both outcomes are counted twice, so
\[
  \mu(x\prec y)+\mu(y\prec x)<1+\tfrac38=\tfrac{11}{8}.       \tag{2}
\]

\subhead{Choosing and testing a slot.}
A trace allowing \(y\prec x\) also allows \(y'\prec x\) for every member
\(y'\) before \(y\) on the list, since all remaining orders agree on the
order of the list. We use half the bound in (2) as our threshold. The
members \(y\) with \(\mu(y\prec x)>\tfrac{11}{16}\) therefore form an
initial segment of the list. We choose the slot just after this segment,
which may be empty or the whole list. For every member \(y\) before the
slot we have \(\mu(x\prec y)<\tfrac{11}{16}\) by (2), and for every member
\(y\) after it we have \(\mu(y\prec x)\le\tfrac{11}{16}\) by the choice of
the slot.

We test the slot by comparing \(x\) with the members immediately before and
after it, when present. If \(x\) belongs in the slot, we insert it there.
Otherwise we call the attempt a \emph{failure}. One of the comparisons then
has an outcome allowed only by traces whose combined mass \emph{before
either comparison} was at most \(11/16\). We eliminate all other traces.
The key \(x\) is still unplaced, and a later attempt may use another list.

Thus a successful insertion and a failure each cost at most two
comparisons. A failed attempt leaves at most \(11/16\) of the weight at the
start of the attempt. We can therefore use \(15/16\) as a common bound on
the fraction of weight left after a failure or a deferral. A key is
deferred at most once per batch, and is inserted at most once per batch,
since it leaves its list during the procedure only by being deferred.

\subsection{When to build and reuse lists}\label{sec:clock}

We still have to decide which height to use for the labels. Suppose we want
to use a collection of lists from height \(j\) down to height \(i+1\). Even
at the last cut, we want to satisfy the bound on the number of lists in
Section~\ref{sec:select}. We therefore use labels from calls well below
height \(i\). A key gets no label in a trace if it fails to reach the
height used for the labels. If we build lists for a long stretch of
heights, many keys may be deferred. If we build them for short stretches
only, we pay for inserting the same keys again and again. The right length
depends on how far down each key goes, which we do not know. We therefore
try a long stretch first, and only for the keys deferred there do we try
its two halves.

\subhead{The intervals.}
We write \((i,j]\) for the interval of heights \(i+1,\ldots,j\). Starting
with \((0,H]\), we split each interval of length at least two into two
intervals as equal in length as possible. This gives a binary tree whose
leaves are the singleton intervals. It has depth at most \(\ceil{\log H}\).
For each interval \((i,j]\) we build a separate collection of lists in each
call at height \(j\). We pass the lists down to the descendants,
restricting them to the keys of each call. The lists serve for cuts at
heights \(j,\ldots,i+1\) and expire at height \(i\).

\subhead{Labels for \((i,j]\).}
We look \(\ell=3h+5\) levels below height \(i\). We will see at the end of
this subsection why this choice of \(\ell\) suffices. The \emph{address} of
a call is the sequence of left and right choices on the path to it from the
root. Suppose \(i\ge\ell\). In each trace of positive weight, a key of the
batch that enters a call at height \(i-\ell\) gets the address of that call
as its label, whether or not the call then discards it. A key that enters
no such call is unlabelled in that trace. We order addresses
lexicographically, with left before right, and build \(8\cdot2^{i-\ell}\)
lists.

All remaining orders agree on the cuts already learned and hence on the
current call. The labels are therefore well defined before the trace is
known. They have the two properties required in Section~\ref{sec:insert}.
At the cut where the paths of two keys with distinct addresses part, the
key going left precedes the key going right, in agreement with the order of
the addresses. A call at height \(i-\ell\) receives at most \(2^{i-\ell}\)
keys, one eighth of the number of lists.

If \(i<\ell\), all keys are unlabelled in all traces and both properties
hold trivially. Every key of the batch is then deferred, and the lists stay
empty.

\Needspace{14\baselineskip}
\subhead{The schedule.}
The procedure \algo{Cut} describes the work in a call at height \(j>0\). It
receives the keys of the call together with the lists still in use,
restricted to these keys. At height zero there is nothing to do.

\begin{center}
\begin{minipage}{.96\linewidth}
\hrule\medskip
\noindent\textbf{Cut}\((j)\)\hfill \textit{Process heights in decreasing order along each path}\\[3pt]
\begin{tabular}{@{}r@{\quad}p{.91\linewidth}@{}}
1 & Discard the lists built for intervals \((i',j']\) with \(i'=j\).\\
2 & For each interval \((i,j]\) with upper endpoint \(j\), longest first,
    offer the keys currently on no list to the procedure of
    Section~\ref{sec:insert}, with \(8\cdot2^{\max(0,i-\ell)}\) new lists and
    the labels for \((i,j]\).\\
3 & If the plan stops, return. Otherwise discard the prescribed keys,
    restricting the lists accordingly. Find the median cut of the remaining
    keys as in Section~\ref{sec:select}.\\
4 & Pass to each child every list restricted to the keys of that child, and
    process the children in the order specified by the plan.
\end{tabular}
\par\medskip\hrule
\end{minipage}
\end{center}

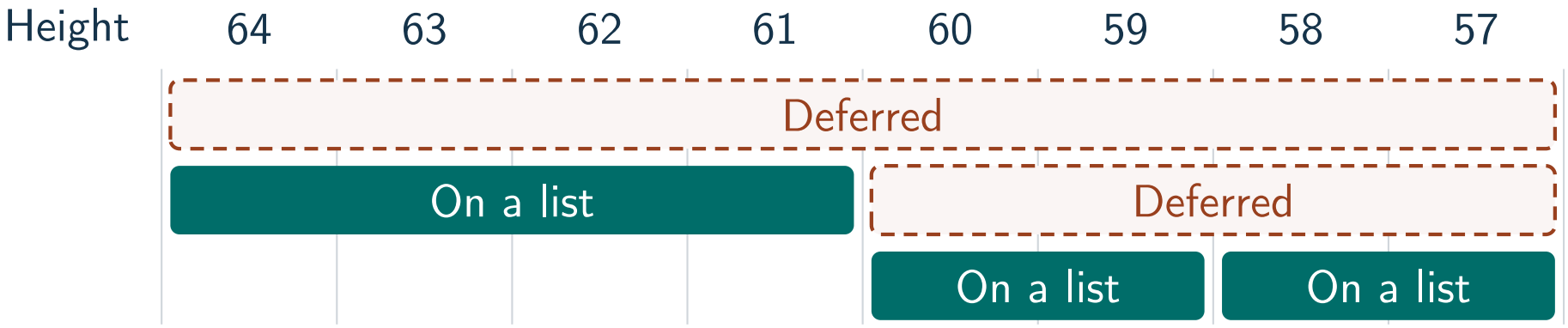
\begin{figure}[ht]
\centering
\begin{tikzpicture}[x=1.35cm,y=.66cm,font=\small\sffamily]
\foreach \x in {0,...,7} {
  \node[text=ink] at (\x+.5,1) {\the\numexpr64-\x\relax};
  \draw[ink!20] (\x,.53) -- (\x,-2.45);
}
\draw[ink!20] (8,.53) -- (8,-2.45);
\node[anchor=east,text=ink] at (-.08,1) {Height};
\foreach \x/\y/\w in {0/0/8,4/-1/4}{
  \draw[draw=rust,densely dashed,thick,fill=rust!5,rounded corners=2pt]
    (\x+.05,\y-.4) rectangle (\x+\w-.05,\y+.4);
  \node[text=rust] at (\x+.5*\w,\y) {Deferred};
}
\foreach \x/\y/\w in {0/-1/4,4/-2/2,6/-2/2}{
  \fill[sea,rounded corners=2pt]
     (\x+.05,\y-.4) rectangle (\x+\w-.05,\y+.4);
  \node[white] at (\x+.5*\w,\y) {On a list};
}
\end{tikzpicture}
\caption{Eight consecutive heights on one key's path when \(H=64\). Each row
shows intervals of one length. At height 64 the key is deferred for
\((56,64]\), and then put on a list for the first half, \((60,64]\), which
serves for four cuts. At height 60 it is deferred for the second half,
\((56,60]\), and then put on a list for \((58,60]\). It is next offered at
height 58, where it is put on a list for \((56,58]\).}\label{fig:clock}
\end{figure}

A key on a list for some interval is not offered again until that interval
ends. A key deferred for an interval with children is offered again at the
start of each child interval it reaches while on no list. The first child
interval starts immediately. Figure~\ref{fig:clock} shows an example. The
last interval treated in step~2 is the singleton \((j-1,j]\), so every key
retained at the cut is either on a list or has just been deferred for this
singleton. The latter are the loose keys of Section~\ref{sec:select}.

\subhead{The number of lists at a cut.}
Consider a cut at any height \(j>0\). Each nonempty list in use was built
for an interval \((i,j']\) containing \(j\), so \(i<j\). Also \(i\ge\ell\),
since for \(i<\ell\) we defer every key. Thus a collection with a nonempty
list contains at most \(8\cdot2^{i-\ell}\le8\cdot2^{j-\ell}\) lists. On the
path to the current call we build at most one collection per interval. The
tree has fewer than \(2H\) intervals, so the number \(g\) of nonempty lists
satisfies
\[
      g\le 2H\cdot8\cdot2^{j-\ell}\le2^{h+4+j-(3h+5)}\le2^{j-2h},
\]
since \(H\le2^h\). This is the bound needed in Section~\ref{sec:select}. In
particular, at heights \(j\le\ell\) all lists are empty. Every key at such
a cut is loose.

\subsection{Paying for deferrals and failures}\label{sec:weight}

Let \(P\) be the number of failures and deferrals so far. We first show
that \(P\) also controls the other costs of the lists, and then bound
\(P\).

\subhead{Insertions and loose keys.}
Suppose we offer a key to the list procedure for an interval other than
\((0,H]\). If the key had been on a list for the parent interval or any
interval containing the parent, that list would still be in use. Thus we
must have offered the key when the parent interval started and deferred it.
Each deferral therefore leads to at most two further offers, one for each
child interval. Each key is offered at most once for \((0,H]\), so there
are at most \(r+2P\) offers in all. Each offer gives at most one insertion.
With at most two comparisons for each insertion and each failure, we build
all the lists using \(O(r+P)\) comparisons. The number of loose keys,
summed over all cuts, is at most \(P\), since each occurrence comes from a
separate deferral for a singleton interval.

\subhead{The weight of the true trace.}
The total weight is initially at most \(W\). Each deferral or failed
insertion attempt reduces it by at least a sixteenth. On the other hand,
the total weight is at least the weight of the \emph{true trace}, the trace
of the actual order. This weight starts at one and changes only when we
defer a key that the true trace leaves unlabelled, in which case it is
halved. If \(Q\) counts these deferrals, then
\[
     2^{-Q}\ \le\ \text{total weight}\ \le\ W(15/16)^P,
     \qquad\text{so}\qquad
     P\log(16/15)\le Q+\log W.                              \tag{3}
\]
Deferrals of keys labelled in the true trace need no separate bound. They
are paid for by the weight of other traces.

\subhead{Each key contributes \(O(h)\) to \(Q\).}
Consider a key and let \(k\) be the height of the last call it enters in
the true trace. Suppose the key is deferred for \((i,j]\) and is unlabelled
in the true trace. Since it entered a call at height \(j\), we have \(j\ge
k\). Moreover \(i-\ell<k\), since otherwise the key would enter a call at
height \(i-\ell\ge0\) and get its address as label. Thus the interval
\((i,j]\) contains a height in the window
\[
                 \{k,k+1,\ldots,k+\ell\}.
\]

We count the intervals of the tree that meet the window. Those not
contained in it contain its first or last height. The intervals at any one
depth are disjoint, so there are at most two of these per depth and
\(O(h)\) in all, since \(\ceil{\log H}\le h\). The intervals contained in
the window form disjoint full binary subtrees with at most \(\ell+1\)
leaves in total. Together these subtrees have fewer than \(2(\ell+1)\)
nodes. The key is deferred at most once for each interval, so it
contributes \(O(h)\) to \(Q\).

Summing over the keys gives \(Q=O(rh)\), and (3) then gives
\[
                         P=O(rh+\log W).
\]
These bounds hold at every point of the execution. In particular there
cannot be an infinite sequence of failures, so the algorithm terminates.

\subhead{The total cost.}
Building the lists takes \(O(r+P)\) comparisons. By (1), finding all the
cuts takes \(O(r)\) comparisons plus \(O(P)\) for loose keys. The plan and
the cuts determine the trace. Thus we have learned the trace using
\(O(r+P)=O(rh+\log W)\) comparisons in the worst case. This proves
Lemma~\ref{lem:median}.\hfill\(\square\)

\Needspace{9\baselineskip}
\section{Discussion}\label{sec:discussion}

\subsection{Relation to earlier techniques}

A median cut tells us which half contains the winner of each set. More
generally, if we partition the keys into consecutive intervals by rank,
the winner of each set lies in the highest interval the set meets.

Bar-Noy, Motwani and Naor~\cite{BMN} used this idea for special families of
sets, including the family of hyperplanes of a finite projective geometry.
As described by Desper~\cite[Sect.~5]{Desper}, their algorithm selects keys
at prescribed ranks to form the intervals. For arbitrary families, searching
the intersection of each set with the highest interval it meets can still be
expensive. We partition the surviving keys repeatedly, using the results of
earlier comparisons to determine later partitions.

Consider a fixed family of \(n\) sets on \(n\) keys. Fredman observed that
we can specify the winner of each set by recording how many sets each key
wins~\cite[Sect.~7]{GYY}. Indeed, suppose two orders gave different lists of
winners but the same counts. For each list we sum the ranks of the winners,
counting one winner per set and using ranks in the first order for both
lists. The first sum is strictly larger, since each change of winner
decreases the rank. Equal counts, however, give equal sums. The counts sum
to \(n\), so there are at most \(\binom{2n-1}{n-1}\) possible vectors of
counts. This gives an \(O(n)\)-bit description of the answer. The counting
argument gives little guidance as to which keys to compare.

A trace determines the relative order of every pair of keys separated by
one of its cuts. We use this information to choose a list and a slot to test.

We use weights much as in insertion searches for sorting under partial
information. Moran and Yehudayoff~\cite{MY} give a pointwise version of
Fredman's sorting bound. Given a distribution on the orders of \(r\)
keys, their algorithm uses at most \(\log(1/p)+2r\) comparisons on
each order of probability \(p>0\). We assign weights
to partial outcomes, namely the traces. Two traces can be consistent with
very different numbers of orders. Even if we know the order of the keys in a
list, a single trace can admit several slots in the list for a new key. Our
choice of list limits the fraction of the weight carried by traces
consistent with both outcomes of a comparison between the new key and a
member of that list.

In their multiselection algorithm, Chan and Lee~\cite[p.~5, footnote~1 of
the manuscript]{CL} also sort groups of keys and then select from the
resulting lists. For stronger bounds on selection from sorted lists see
Kaplan, Kozma, Zamir and Zwick~\cite[Theorem~10]{KKZZ}. Here we decide which
keys to put in each group as we test the predictions, and the successive
selection problems depend on the earlier cuts.

\subsection{The remaining gap}

Can a deterministic algorithm find a maximum of each of \(n\) sets on
\(n\) keys using \(O(n)\) comparisons in the worst case? If one set
contains all \(n\) keys, finding its maximum alone requires at least
\(n-1\) comparisons. A randomized algorithm uses \(O(n)\) comparisons in
expectation for all the sets together.

For \(n\) sets on \(n\) keys, two parts of our analysis would have to
improve to give a linear bound by this method. We can specify the forest
in \(O(n)\) bits, but for each forest
edge we also record whether its endpoints are separated and, if so, at which
level. Even if there were only \(2^{O(n)}\) possible traces, the bound in
Lemma~\ref{lem:median} would still include the term \(nh\) for \(r=n\).
Fredman's count of the possible answers alone leaves both issues unresolved.

A second question concerns running time. Our algorithm may enumerate
all \(n!\) orders of the keys. Can a deterministic algorithm achieve the
worst-case bound of \(O(n\log\log n)\) comparisons in
Theorem~\ref{thm:sets} while running in time polynomial in \(n\)?

\section*{Acknowledgment}
I used OpenAI Codex with GPT-6.3-Astra extensively in developing the
algorithm and proving the comparison bound. I also used it to check the
proofs, write the Lean formalization, carry out computational experiments,
review the literature and draft and edit this paper. I used Claude Opus
5.6 to revise the presentation of the proofs of Lemmas~\ref{lem:median}
and~\ref{lem:forest}. It also suggested some technical improvements.

\Needspace{9\baselineskip}
\end{document}